\documentclass[5p,twocolumn,authoryear]{elsarticle}

\usepackage{amsmath,amssymb}
\usepackage{graphicx,array,xcolor,booktabs,tabularx}
\usepackage[hidelinks]{hyperref}
\graphicspath{{figures/}}
\DeclareGraphicsExtensions{.pdf,.png,.jpg}

\newcommand{\introduction}{\section{Introduction}}
\newcommand{\conclusions}{\section{Conclusions}}
\newcommand{\tophline}{\toprule}
\newcommand{\middlehline}{\midrule}
\newcommand{\bottomhline}{\bottomrule}
\makeatletter\g@addto@macro\@floatboxreset\centering\makeatother

\journal{Atmospheric Research}

\begin{document}

\begin{frontmatter}

\title{Realistic heavy-rainfall intensity in day-1 forecasts of the WeatherEx Forecasting System
(WFS v1) over India: verification against IMD gauge-based rainfall and four global models in 2026}

\author[ex]{Akshay Sunil\corref{cor1}}
\ead{akshaysunil172@gmail.com}
\author[ex]{Rashad P E}
\author[ex]{Hari Krishnan Suresh Varma}
\author[ex]{Sooraj P}
\cortext[cor1]{Corresponding author.}
\affiliation[ex]{organization={WeatherEx, Experiqs Private Limited},
            addressline={7th Floor, Rahul Bajaj Technology Innovation Centre, 7022, Powai},
            city={Mumbai},
            postcode={400076},
            state={Maharashtra},
            country={India}}

\begin{abstract}
Heavy-rainfall warnings over India require forecasts that capture both the intensity of monsoon
convection and its interaction with orography. We evaluate day-1 precipitation forecasts of the
WeatherEx Forecasting System version 1 (WFS v1), a customised numerical weather prediction system,
in its regional configuration at 9\,km over South Asia, which is driven by GFS at its lateral
boundaries and has physics customised for the region. Forecasts for 208 days between January and
October 2026 are compared with those of four global systems (ECMWF IFS and AIFS, NCEP GFS and the
Met Office UM) and verified against the merged gauge--satellite rainfall analysis of the India
Meteorological Department (IMD). WFS reproduces the observed rainfall intensity: its frequency of
heavy rain ($\ge$64.5\,mm\,d$^{-1}$) is within 5\,\% of the gauge-based value and its 99th
percentile of daily rainfall (49.5\,mm\,d$^{-1}$) matches the observed 49.8\,mm\,d$^{-1}$, whereas
the IFS, GFS and AIFS underpredict the frequency of heavy rain by 33--50\,\%. WFS retains
84--91\,\% of the observed spatial variability at 90--260\,km scales (IFS: 36--58\,\%, AIFS:
1--16\,\%), resolves the narrow rainfall maximum along the Western Ghats and, among the
physics-based systems, times the afternoon rainfall maximum over central India best. Its main
weaknesses are the grid-scale placement of heavy rain, with lower equitable threat scores and more
false alarms than the global systems, a wet bias outside the monsoon season and a 3--4\,h
precipitation spin-up. Satellite estimates record less than half of the heavy-rain events seen by
the gauges, so gauge observations are essential for judging heavy-rain intensity.
\end{abstract}


\end{frontmatter}

%% ---------------------------------------------------------------------------
%% Front matter, introduction and methods (included by wfs_precip.tex)
%% ---------------------------------------------------------------------------
\introduction

Skilful prediction of daily rainfall over South Asia remains one of the most demanding
tasks in numerical weather prediction (NWP). The Indian summer monsoon supplies most of
the annual rainfall of the subcontinent and modulates its agricultural output and economy
\citep{Webster1998,Gadgil2006}, and short-range forecasts of heavy rainfall underpin
flood, landslide and agricultural advisories. Despite steady progress in the skill of
global NWP systems, tropical precipitation is still the weakest link in the forecast
chain: models rain too often and too lightly \citep{Stephens2010,Dai2006}, they phase
the diurnal cycle of continental convection too early \citep{Dai2006}, and they
underestimate the extreme accumulations produced by organised convection interacting
with steep orography such as the Western Ghats and the Himalayan foothills
\citep{Mukhopadhyay2021,Ashrit2020}.

Two complementary routes are being pursued to close this gap. The first is to increase
the resolution of global models. Operational global systems now run at grid spacings of
9--13\,km \citep{Malardel2016,Harris2013,Walters2019}, and \citet{Krishna2025} showed that
a 6.5\,km cubic-octahedral version of the Global Forecast System improves the
representation of orographic rainfall over India relative to the 12.5\,km linear-grid
GFS T1534 \citep{Mukhopadhyay2019}. The second route is to concentrate resolution and
physical realism where they matter most, either with regional models driven at their lateral
boundaries by global forecasts or with unstructured Voronoi meshes that refine a global mesh over
the region of interest \citep{Ringler2008,Skamarock2012}; both allow physics schemes to be tailored
to the regional climate \citep[e.g.,][]{Prein2015}. Since 2023 a third route has
emerged:
machine-learned global models \citep{Lam2023,Bi2023}, of which the ECMWF Artificial
Intelligence Forecasting System \citep[AIFS;][]{Lang2024} has run operationally since
2025 and produces precipitation as a diagnosed output \citep{BenBouallegue2024}.

Whether such a customised system adds value over the leading global centres has to be
demonstrated against observations, and over South Asia this demonstration is
complicated by the scarcity of sub-daily gauge data, the known deficiencies of
satellite estimates over orography \citep{Shige2013}, and the sensitivity of
grid-point verification to the ``double-penalty'' problem at high resolution
\citep{Ebert2008,Gilleland2009}. Most published evaluations over India compare one
model with its predecessor \citep[e.g.,][]{Durai2014,Mukhopadhyay2019,Krishna2025}
or two global models with each other \citep{Prakash2016}; few place a customised
NWP system alongside the current generation of physics-based and machine-learned global
models.

In this paper we evaluate day-1 precipitation forecasts from the WeatherEx Forecasting
System version 1 (WFS v1), a customised numerical weather prediction (NWP) system, in its
high-resolution regional configuration, which runs at 9\,km over South Asia with physics
customised for the region, including double-moment microphysics. We compare it with four leading global systems -- the ECMWF
Integrated Forecasting System (IFS), the ECMWF AIFS, the NCEP Global Forecast System
(GFS) and the Met Office Unified Model (UM) -- over seven months of 2026 that span the
winter, pre-monsoon, monsoon and post-monsoon seasons. The reference is the daily gauge--satellite merged rainfall analysis of the India
Meteorological Department (IMD), which is anchored to the Indian rain-gauge network.
Following the structure of \citet{Krishna2025}, we first examine the scale-dependent variance of the precipitation
fields (the precipitation analogue of a kinetic energy spectrum), then the seasonal mean
biases over the domain and over the orographic regions of the Western Ghats and northeast
India, and then categorical, neighbourhood and distributional skill, the diurnal cycle,
a heavy-rainfall case and the sensitivity of the conclusions to the choice of reference. The models, data and methods are described in
Sect.~\ref{sec:data}, the results are presented in Sect.~\ref{sec:results}, and the
conclusions are summarised in Sect.~\ref{sec:conclusions}.

%% ---------------------------------------------------------------------------
\section{Models, data and methodology}\label{sec:data}

\subsection{The WFS forecast system}\label{sec:wfs}

\begin{figure}[!htb]
\includegraphics[width=\columnwidth]{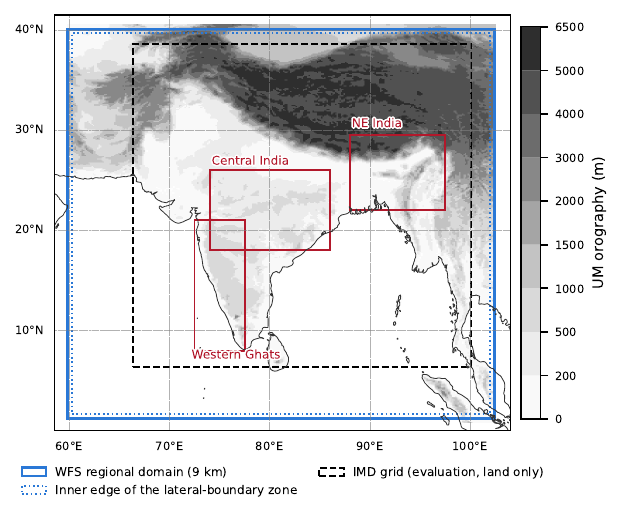}
\caption{The WFS regional domain (blue; 9\,km, 480\,$\times$\,480 grid points) with the inner edge
of its five-point lateral-boundary relaxation zone (dotted), the IMD analysis grid (dashed;
verification uses its land cells with data) and the verification regions used in
Table~\ref{tab:regions} (red boxes, land cells only). Shading: orography (m) of the UM global
model.}
\label{fig:domain}
\end{figure}

WFS v1 is a customised NWP system developed with customised physics for the Indian region by
WeatherEx, the product division of Experiqs Private Limited. WeatherEx runs WFS in two
configurations: a global configuration on a spherical centroidal Voronoi mesh
\citep{Ringler2008,Skamarock2012} and a high-resolution regional configuration over South Asia.
This study evaluates the regional configuration, referred to as WFS in the following. It solves the
fully compressible, non-hydrostatic equations on a single domain of 480\,$\times$\,480 grid points
with a horizontal spacing of 9\,km on a Mercator projection, which covers the Indian subcontinent,
the Arabian Sea, the Bay of Bengal, the Himalaya and the southern Tibetan Plateau
(1.2--40.1$^\circ$\,N, 59.8--102.4$^\circ$\,E; Fig.~\ref{fig:domain}). The variables are staggered
on an Arakawa C grid, with the scalars at the cell centres and the velocity components on the cell
faces. The model has 50 vertical levels, from a lowest layer about 50\,m deep up to a model top at
50\,hPa (about 20\,km); a 5\,km deep damping layer below the top absorbs upward-propagating gravity
waves, and the equations are integrated with an adaptive time step of up to 36\,s. Its horizontal
spacing is as fine as that of the highest-resolution operational global models
(Table~\ref{tab:models}), so that the Western Ghats, the Himalaya and the other orographic barriers
of South Asia are represented at kilometre scale. At its lateral boundaries WFS is driven by NCEP GFS
forecasts, which are provided every 6\,h and blended into the model solution over a relaxation zone
five grid points (45\,km) wide. There is a single domain without nesting, and no nudging is applied
in the interior, so that the forecast inside the domain is constrained only by the initial and
boundary data.

The physics suite of WFS builds on established schemes that have been customised for monsoon and
orographic rainfall (Table~\ref{tab:models}). Cloud and precipitation microphysics uses the
double-moment bulk scheme of \citet{Morrison2009}, which predicts both the mass and the number
concentration of rain, snow, cloud ice and graupel, so that the raindrop size distribution can
evolve independently of the rain mass; compared with single-moment schemes, this improves the
simulation of stratiform rain in organised convective systems. Deep convection is parameterised
with the Kain--Fritsch scheme \citep{Kain2004}, an entraining--detraining plume model with a
closure based on the removal of convective available potential energy, and turbulent mixing in
the boundary layer with the non-local Yonsei University (YSU) scheme, which treats entrainment at
the top of the boundary layer explicitly \citep{Hong2006}. Surface fluxes follow Monin--Obukhov
similarity theory, longwave and shortwave radiation are computed every 9\,min with the RRTMG
schemes \citep{Iacono2008}, the convection scheme is called every 5\,min, and subgrid orographic
gravity-wave drag is parameterised. The land surface is represented by the Noah land-surface
model with four soil layers and 21 land-use categories \citep{Chen2001,Ek2003}; urban physics is
not used.

The configuration of these schemes was customised for the realism of clouds and rainfall. The
double-moment microphysics replaces the single-moment treatment of the default configuration, to
obtain more realistic droplet and raindrop size distributions. Cloud--radiation interaction is
switched on, so that the predicted cloud cover modifies the radiative fluxes and the surface energy
budget. A convection parameterisation is retained at 9\,km because deep convection is only partly
resolved at this spacing, and it is called every 5\,min. Longwave and shortwave radiation use one
consistent band-based approach, called every 9\,min, that is, one minute per kilometre of grid
spacing. The boundary-layer scheme is called at every time step; this is more expensive than a
longer call interval but removes any lag in the turbulent response to surface heating. Gravity-wave
drag compensates for the orography that a 9\,km grid cannot fully resolve.

The dynamical settings were chosen for numerical stability and control. The vertical coordinate is
a hybrid terrain-following coordinate with a custom stretching of the levels, which resolves the
near-surface layer with a lowest layer about 50\,m deep and reduces the imprint of the terrain on the
upper levels. The off-centering of the vertically implicit acoustic step is raised well above its
default, vertical-velocity damping is applied, and the absorbing layer in the upper 5\,km of the
model reduces the reflection of gravity waves from the model top. Horizontal diffusion is computed
from the resolved horizontal deformation \citep{Smagorinsky1963} rather than with fixed
coefficients: the constant horizontal and vertical diffusion coefficients are set to zero and no
sixth-order numerical filter is applied, so that the mixing is entirely flow-dependent. Moisture
and other scalars are transported with monotonic, and therefore positive-definite, advection
\citep{Skamarock2006}, which avoids negative mixing ratios and spurious new extrema.

Forecasts are initialised daily at 00:00\,UTC from initial conditions derived from the same
observational data sets and with the same methodology as those of the NCEP GFS; the initial
state is interpolated to the WFS grid from 34 vertical levels of the analysis, and GFS forecasts
provide the lateral boundary conditions. Because WFS starts from essentially the same analysis as
GFS and is driven by GFS at its boundaries, differences between their forecasts over India mainly
reflect the resolution and physics of WFS rather than the initial state or the large-scale flow
entering the domain.
Total precipitation is the sum of the convective (rainc) and grid-scale (rainnc) accumulations
and is archived hourly. The hourly day-1 precipitation on the 479\,$\times$\,479 mass points of
the domain was upscaled to the 0.25$^\circ$ IMD grid for verification (Sect.~\ref{sec:proc}).

\subsection{Global models}

The four global systems were chosen because they are the most widely used operational
global forecasts and because their 2026 forecasts are openly archived.
Table~\ref{tab:models} summarises their configurations.
The ECMWF IFS high-resolution forecast runs at TCo1279 (about 9\,km) with 137 levels and
4D-Var initial conditions; deep convection is parameterised with the bulk mass-flux scheme
described by \citet{Bechtold2008,Bechtold2014}. Its precipitation was taken from the ECMWF
open-data archive, where it is interpolated to a 0.25$^\circ$ grid and available every
3\,h. AIFS Single \citep{Lang2024} is a graph-transformer model trained on ERA5 and
fine-tuned on operational IFS analyses. It is initialised from the IFS analysis and
predicts 6-hourly precipitation on its native N320 grid (about 31\,km); open data are
provided at 0.25$^\circ$. GFS uses the FV3 finite-volume cubed-sphere dynamical core
\citep{Harris2013} at C768 (about 13\,km) with the scale-aware mass-flux convection
scheme of \citet{Han2017}; 3-hourly accumulations were obtained from the 0.25$^\circ$
output by differencing the 6-hourly accumulation buckets. The Met Office UM global
configuration \citep{Walters2019,Willett2026} runs on an N1280 grid (about 10\,km) with 70 levels; the
UM version recorded in the 2026 output files is 13.8. Hourly accumulations on the native
grid were obtained from the Met Office open-data archive.
The operational versions during the verification period were IFS Cycle 49r1 until 11 May 2026
and Cycle 50r1 from 12 May 2026, when AIFS Single was also upgraded from version 1 to version 2
\citep{ECMWF50r1}; GFS version 16, since version 17 was not implemented before the end of the
period; and the UM Global Atmosphere 8.0 and Global Land 9.0 configuration (GA8GL9), operational
for global NWP since May 2022 \citep{Willett2026}. The ECMWF upgrade in the middle of the period
is not separated in the analysis.

For all models the 00:00\,UTC run of the same day is used, and the evaluation is
restricted to the first 24\,h of the forecast (day~1, valid 00:00--24:00\,UTC), the only
lead time archived for WFS. All systems therefore start from analyses valid at the same
time.

\begin{table*}[!t]
\caption{Configuration of the forecast systems compared. Grid spacings are nominal cell
spacings. ``Output'' gives the grid and
accumulation interval of the archived precipitation used here.}
\label{tab:models}
\footnotesize
\renewcommand{\arraystretch}{1.12}
\begin{tabularx}{\textwidth}{>{\raggedright\arraybackslash}p{2.1cm}*{5}{>{\raggedright\arraybackslash}X}}
\tophline
 & WFS & IFS & AIFS Single & GFS & UM global \\
\middlehline
Type & Regional (South Asia), physics-based, customised physics & Global, physics-based & Global, machine-learned & Global, physics-based & Global, physics-based \\
Dynamical core & Non-hydrostatic, fully compressible; Arakawa C grid, Mercator projection & Spectral, semi-Lagrangian, TCo1279 & Graph transformer (encoder--processor--decoder) & FV3 cubed sphere, C768 & ENDGame, semi-Lagrangian, N1280 \\
Grid spacing & 9\,km (480\,$\times$\,480 points) & $\approx$9\,km & $\approx$31\,km (N320) & $\approx$13\,km & $\approx$10\,km \\
Vertical levels & 50 (top $\approx$20\,km) & 137 & 13 pressure levels & 127 & 70 \\
Initial / boundary conditions & As GFS (same observations and methodology); 34 input levels; lateral boundaries from GFS every 6\,h & IFS 4D-Var & IFS analysis & GFS hybrid 4D-EnVar & UM hybrid 4D-Var \\
Deep convection & Kain--Fritsch \citep{Kain2004} & Bulk mass flux \citep{Bechtold2014} & n/a (learned) & Scale-aware mass flux \citep{Han2017} & Mass flux \citep{Walters2019} \\
Microphysics & Double-moment \citep{Morrison2009} & Single-moment, prognostic & n/a & GFDL single-moment \citep{Chen2013} & Single-moment \citep{Willett2026} \\
PBL / land & YSU \citep{Hong2006}; Noah, 4 soil layers \citep{Chen2001} & Moist EDMF \citep{Kohler2011}; HTESSEL \citep{Balsamo2009} & n/a & sa-TKE-EDMF \citep{Han2019}; Noah \citep{Ek2003} & Non-local \citep{Lock2000}; JULES \citep{Best2011} \\
Output used & 9\,km (South Asia), 1\,h & 0.25$^\circ$, 3\,h & 0.25$^\circ$, 6\,h & 0.25$^\circ$, 3\,h & 10\,km, 1\,h \\
\bottomhline
\end{tabularx}
\end{table*}

\subsection{Reference data}

The reference is the daily merged gauge--satellite rainfall analysis that IMD and the
National Centre for Medium Range Weather Forecasting (NCMRWF) produce in real time on a
0.25$^\circ$ grid over India \citep{Mitra2009,Mitra2014}, the same family of data that
\citet{Krishna2025} used to verify their heavy-rainfall case. The analysis combines
quality-controlled daily reports of the Indian rain-gauge network with GPM satellite
estimates, which provide the first guess between gauges \citep{Mitra2009}. It covers the
Indian land area (66.5--100$^\circ$\,E, 6.5--38.5$^\circ$\,N; 4964 grid cells with data) and
was downloaded for every date of the study from the IMD real-time data portal
\citep{IMDRT}.

Each IMD daily field is the 24\,h accumulation ending at 03:00\,UTC (08:30 IST) on the date of
the file. We verified this convention against hourly CMORPH2 satellite estimates (see below):
the mean spatial correlation between the IMD field dated $L$ and CMORPH2 is 0.60 for the
window 03:00\,UTC on $L-1$ to 03:00\,UTC on $L$, but only 0.24 for the following 24\,h. The
day-1 forecast valid 00:00--24:00\,UTC on day $D$ is therefore compared with the IMD
analysis dated $D+1$ (03:00\,UTC on $D$ to 03:00\,UTC on $D+1$), with which it overlaps by
21\,h. The global forecasts could be accumulated over the IMD window, but the WFS output
ends at 24\,h, so all systems are verified over 00:00--24:00\,UTC for consistency. The
effect of the 3\,h offset is quantified in Sect.~\ref{sec:sensitivity} and is small.

Two further datasets are used. The CPC Unified gauge analysis
\citep[0.5$^\circ$;][]{Xie2007,Chen2008} provides an independent gauge-based check of the
seasonal and regional means. The CMORPH2 satellite product \citep[0.25$^\circ$, 30\,min;][]{
CMORPH2NRT,Joyce2004,Xie2017} is used for the diurnal cycle, because the IMD analysis is daily
only, and to quantify the uncertainty that arises from the choice of reference.

\subsection{Verification period and processing}\label{sec:proc}

WFS forecasts were available for 208 initialisation dates in 2026: 1--31 January,
1 March--31 May, 1--31 July, 1--30 September and 1--24 October. February, June and August
were not available for this study. The IMD analysis is available for all 208 dates. We group the dates into winter
(January, 31 days), pre-monsoon (March--May, 92 days), monsoon (July and September, 61 days;
labelled JJAS for consistency with the literature) and post-monsoon (October, 24 days).

All fields were remapped to the IMD 0.25$^\circ$ grid using first-order conservative
(area-overlap) weights. The grid points of the 0.25$^\circ$ global products coincide with the
IMD cell centres, so these products are used without interpolation; the WFS and UM fields are
averaged over all of their output cells within each 0.25$^\circ$ box, and CMORPH2 (whose cells are
offset by 0.125$^\circ$) is averaged over 2\,$\times$\,2 cells. Verification is restricted to
the IMD cells with data on at least 90\,\% of the days, which lie more than 1$^\circ$ inside
the edges of the WFS domain and thus well outside its lateral-boundary relaxation zone. In the following, ``domain'' refers to all 4964 such cells and
``India (land)'' to the 4425 of them inside the outline of India in the Natural Earth
1:50\,m dataset. The fields on their original output grids are retained for the spectra and the regional and
case-study maps.

\subsection{Verification metrics}

Continuous scores are the mean bias, the root-mean-square error (RMSE) of daily totals,
the area-weighted pattern correlation of seasonal mean maps, and the temporal
correlation of area-averaged daily series. Categorical scores are computed from the
$2\times2$ contingency table of hits $a$, false alarms $b$, misses $c$ and correct
negatives $d$ for thresholds that follow the India Meteorological Department categories,
2.5, 15.6, 35.6, 64.5 and 115.6\,mm\,d$^{-1}$, over all land grid cells of India
\citep{Wilks2019}:
\begin{align}
\mathrm{ETS} &= \frac{a-a_\mathrm{r}}{a+b+c-a_\mathrm{r}}, \qquad a_\mathrm{r}=\frac{(a+b)(a+c)}{a+b+c+d}, \\
\mathrm{FBI} &= \frac{a+b}{a+c}, \qquad \mathrm{POD}=\frac{a}{a+c}, \qquad \mathrm{FAR}=\frac{b}{a+b}.
\end{align}
Confidence intervals (95\,\%) for the equitable threat score (ETS) are obtained by
resampling forecast days with replacement 1000 times \citep{Hamill1999}.

Because grid-point scores penalise a high-resolution forecast twice for a small
displacement of a correctly predicted feature, we also compute the fractions skill score
\citep[FSS;][]{Roberts2008}
\begin{equation}
\mathrm{FSS}(n) = 1 - \frac{\sum \left(P_\mathrm{f}-P_\mathrm{o}\right)^2}{\sum P_\mathrm{f}^2+\sum P_\mathrm{o}^2},
\end{equation}
where $P_\mathrm{f}$ and $P_\mathrm{o}$ are the fractions of grid cells exceeding a
threshold within a square neighbourhood of $n\times n$ cells, computed over the IMD land
cells only (fractions are normalised by the number of valid cells in each neighbourhood),
and the sums run over all grid cells and days. Neighbourhoods range from $n=1$ (28\,km) to $n=41$ (about 1140\,km),
and a forecast is considered useful where $\mathrm{FSS}>0.5+f_\mathrm{o}/2$, with
$f_\mathrm{o}$ the observed base rate \citep{Roberts2008,Mittermaier2013}.

The spatial variability of each system is diagnosed with the variance spectrum of daily
precipitation computed by the two-dimensional discrete cosine transform
\citep[DCT;][]{Denis2002} on each output grid over 74--82$^\circ$\,E,
18--26$^\circ$\,N, a square land box over central India that the IMD analysis
covers completely; wavelengths are therefore limited to about 900\,km. This is the precipitation counterpart of the
kinetic energy spectra used by \citet{Skamarock2004} and \citet{Krishna2025}: a model
that resolves less variability than observed at a given scale has an energy-deficient
(``smooth'') spectrum there. Finally, the diurnal cycle is analysed with composites of the
sub-daily accumulations and with the phase of their first harmonic, expressed in local
solar time; because the IMD analysis is daily, this part of the evaluation uses CMORPH2.

%% ---------------------------------------------------------------------------
%% Results and conclusions -- IMD reference version
%% All numbers are taken from tables_imd/stats.json, table_stats.csv, table_regions.csv
%% and table_window_offset.csv (diurnal-cycle numbers from tables/stats.json, CMORPH2)
%% ---------------------------------------------------------------------------
\section{Results and discussion}\label{sec:results}

\subsection{Spatial variance spectra of precipitation}

\begin{figure*}[!t]
\includegraphics[width=\textwidth]{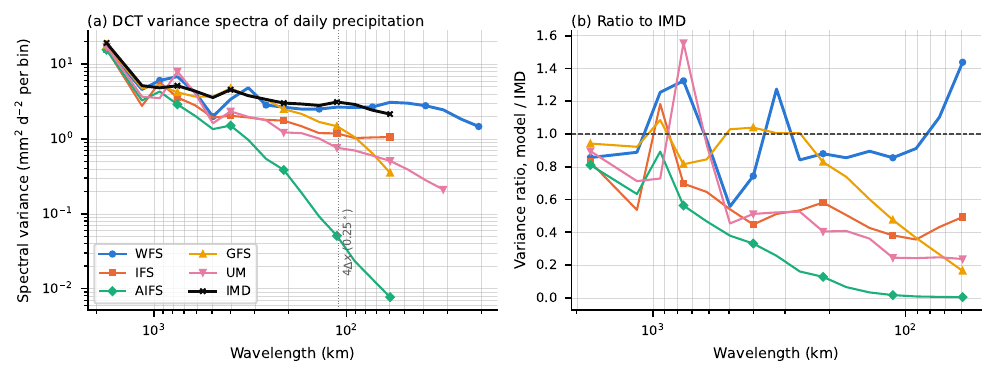}
\caption{(a) DCT variance spectra of day-1 daily precipitation over 74--82$^\circ$\,E,
18--26$^\circ$\,N on each output grid, averaged over all days, and (b) their ratio to the IMD
spectrum (shown only at wavelengths resolved by both grids). The dotted line in (a) marks four
grid lengths of the 0.25$^\circ$ grid. Ratios at wavelengths longer than about 900\,km are
poorly sampled by the box.}
\label{fig:spectra}
\end{figure*}

Figure~\ref{fig:spectra} compares the DCT variance spectra of daily precipitation over
central India with that of the IMD analysis. Between 90 and 260\,km, a range that is well
sampled by the 8$^\circ$ box and resolved by the 0.25$^\circ$ analysis, WFS retains 84--91\,\%
of the observed variance, more than any other system. Over the same range the GFS ratio rises
from 0.37 to about 1, the IFS retains 36--58\,\% and the UM 24--53\,\%, and AIFS only 1--16\,\%,
with almost no variance below 200\,km. At wavelengths shorter than about 80\,km the WFS spectrum exceeds that of IMD.
Because the IMD analysis interpolates between gauges and its effective resolution is limited
by the gauge spacing, its small-scale variance is probably a lower bound on the true variance;
the excess of WFS at the smallest scales is therefore not necessarily an error. The ranking
of the systems is similar to that obtained against satellite estimates, except for the UM,
whose fields are comparatively smooth over central India.

\subsection{Seasonal mean precipitation and bias}

Table~\ref{tab:stats} summarises the continuous scores. Averaged over all 208 days, the
IMD mean over the verification area is 3.00\,mm\,d$^{-1}$. All systems except GFS are too wet:
WFS by +0.54\,mm\,d$^{-1}$ (+18\,\%), IFS by +0.46 (+15\,\%) and AIFS and the UM by +0.33 and
+0.34\,mm\,d$^{-1}$ (+11\,\%), whereas GFS is slightly too dry ($-0.10$\,mm\,d$^{-1}$, $-3$\,\%). WFS has
the largest grid-point RMSE (10.1\,mm\,d$^{-1}$, against 7.7--9.2\,mm\,d$^{-1}$ for the global models), and
AIFS the smallest. The pattern correlations of the mean fields are similar for all systems
(0.74--0.78).

\begin{figure*}[!t]
\includegraphics[width=\textwidth]{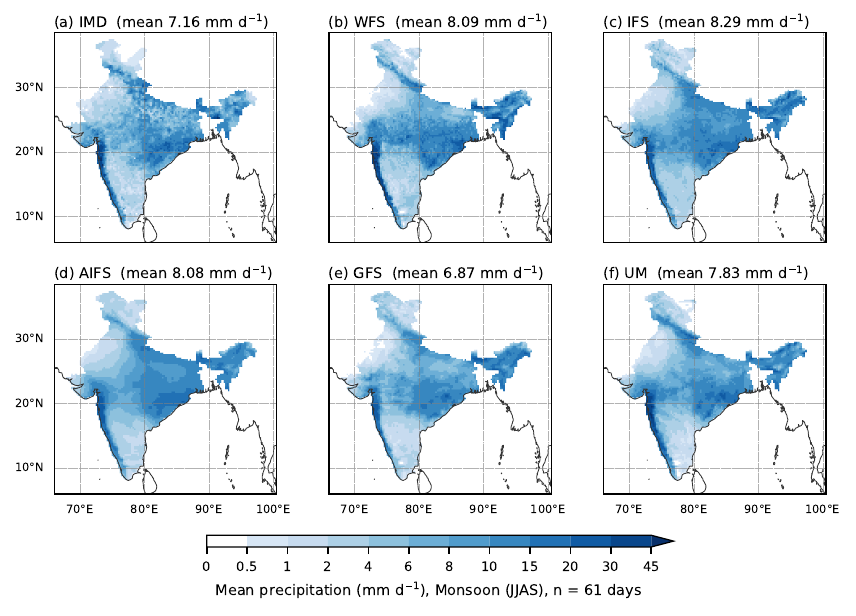}
\caption{Mean day-1 precipitation (mm\,d$^{-1}$) during the monsoon months (July and
September 2026) from (a) IMD, (b) WFS, (c) IFS, (d) AIFS, (e) GFS and (f) UM on the IMD
0.25$^\circ$ grid, shown over the IMD land area. The area mean is given above each panel.}
\label{fig:mean}
\end{figure*}

\begin{figure*}[!t]
\includegraphics[width=\textwidth]{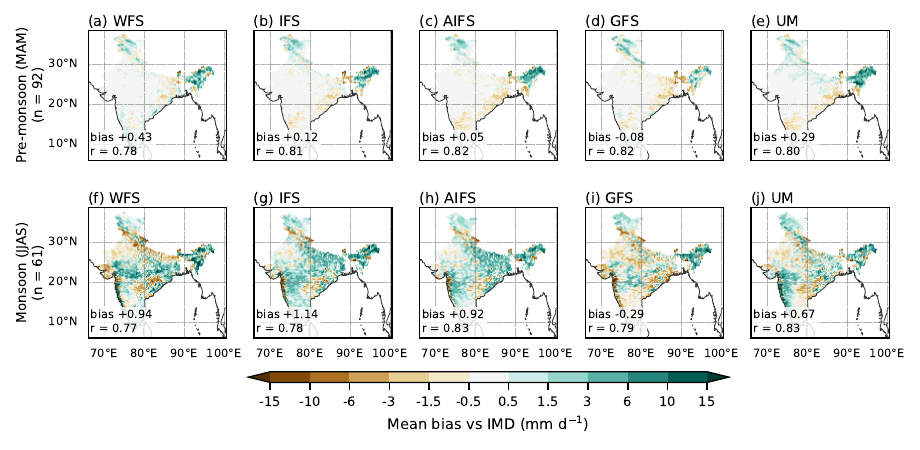}
\caption{Mean bias (mm\,d$^{-1}$) of day-1 precipitation with respect to IMD for (a--e) the
pre-monsoon season (March--May) and (f--j) the monsoon months (July and September). The
area-mean bias and the pattern correlation $r$ of the mean fields are given in each panel.}
\label{fig:bias}
\end{figure*}

The seasonal breakdown shows that the WFS wet bias is largest outside the monsoon. In the
pre-monsoon season WFS exceeds the IMD mean (1.58\,mm\,d$^{-1}$) by 27\,\%, against $-5$ to +18\,\% for
the global models, and in October by 35\,\%. In the monsoon months (Fig.~\ref{fig:mean}), in
contrast, WFS (+0.94\,mm\,d$^{-1}$, +13\,\%) is less wet than the IFS (+1.14\,mm\,d$^{-1}$, +16\,\%) and
similar to AIFS (+0.92\,mm\,d$^{-1}$); the UM (+0.67\,mm\,d$^{-1}$) and GFS ($-0.29$\,mm\,d$^{-1}$) are closest to the
gauges. The bias maps (Fig.~\ref{fig:bias}) show that in the monsoon months the IFS and AIFS are
too wet over almost all of central and eastern India, while WFS is too wet over central and
northeast India but too dry over parts of the Indo-Gangetic Plain, and GFS has a mixture of
wet and dry biases with a pronounced dry bias along the west coast. All systems are too wet
over the hills of northeast India in both seasons. In winter all systems are slightly too wet
(Fig.~\ref{fig:biasA1}); the IFS has the largest winter bias (+0.27\,mm\,d$^{-1}$).

Two independent gauge-based analyses agree closely: over India, the CPC Unified mean differs
from IMD by +1\,\% in the monsoon months (7.41 against 7.31\,mm\,d$^{-1}$) and +11\,\% in the pre-monsoon
season (1.62 against 1.46\,mm\,d$^{-1}$; Table~\ref{tab:regions}). The CMORPH2 satellite estimate, in
contrast, is 15\,\% lower than IMD in the monsoon months and 72\,\% higher in the pre-monsoon season.
The gauge-based verification therefore removes the large pre-monsoon ``dry bias'' that the
global models appear to have against satellite estimates.

\begin{table*}[!t]
\caption{Day-1 verification statistics against IMD over the IMD-covered land area (4964 grid cells of 0.25$^\circ$) and over India (land). Mean: domain-mean precipitation (mm\,d$^{-1}$; the number of days and the IMD domain mean follow the season name; JJAS comprises July and September only); bias: model minus IMD over the domain and over India (land); RMSE: grid-point root-mean-square error of daily totals; PCC: pattern correlation of the seasonal mean map; $r$: correlation of the India (land) daily area-mean series. The best value in each column and season is in bold.}
\label{tab:stats}
\small
\begin{tabular}{llrrrrrr}
\tophline
Season ($n$ days) & Model & Mean & Bias & Bias India & RMSE & PCC & $r$ \\
\middlehline
All (208; obs 3.00) & WFS & 3.53 & +0.54 & +0.55 & 10.06 & 0.75 & 0.98 \\
 & IFS & 3.45 & +0.46 & +0.47 & 8.90 & 0.74 & 0.99 \\
 & AIFS & 3.33 & +0.33 & +0.34 & \textbf{7.69} & \textbf{0.78} & \textbf{0.99} \\
 & GFS & 2.89 & \textbf{-0.10} & \textbf{-0.12} & 9.21 & 0.78 & 0.98 \\
 & UM & 3.33 & +0.34 & +0.34 & 9.14 & 0.78 & 0.98 \\
\middlehline
Winter (Jan) (31; obs 0.30) & WFS & 0.42 & +0.12 & +0.08 & 2.25 & 0.72 & 0.96 \\
 & IFS & 0.57 & +0.27 & +0.20 & 2.31 & 0.71 & \textbf{0.99} \\
 & AIFS & 0.51 & +0.21 & +0.15 & \textbf{1.95} & 0.75 & 0.98 \\
 & GFS & 0.35 & \textbf{+0.05} & \textbf{+0.01} & 2.16 & 0.75 & 0.94 \\
 & UM & 0.48 & +0.18 & +0.14 & 2.20 & \textbf{0.77} & 0.98 \\
\middlehline
Pre-monsoon (MAM) (92; obs 1.58) & WFS & 2.01 & +0.43 & +0.45 & 6.37 & 0.78 & 0.94 \\
 & IFS & 1.70 & +0.12 & +0.12 & 5.68 & 0.81 & 0.94 \\
 & AIFS & 1.63 & \textbf{+0.05} & \textbf{+0.03} & \textbf{5.01} & \textbf{0.82} & 0.93 \\
 & GFS & 1.50 & -0.08 & -0.08 & 5.53 & 0.82 & \textbf{0.94} \\
 & UM & 1.87 & +0.29 & +0.29 & 6.90 & 0.80 & 0.94 \\
\middlehline
Monsoon (JJAS) (61; obs 7.16) & WFS & 8.09 & +0.94 & +0.95 & 16.31 & 0.77 & 0.96 \\
 & IFS & 8.29 & +1.14 & +1.22 & 14.45 & 0.78 & 0.97 \\
 & AIFS & 8.08 & +0.92 & +1.01 & \textbf{12.41} & 0.83 & \textbf{0.98} \\
 & GFS & 6.87 & \textbf{-0.29} & \textbf{-0.32} & 15.13 & 0.79 & 0.95 \\
 & UM & 7.83 & +0.67 & +0.70 & 14.12 & \textbf{0.83} & 0.97 \\
\middlehline
Post-monsoon (Oct) (24; obs 1.34) & WFS & 1.81 & +0.47 & +0.54 & 6.20 & 0.78 & 0.84 \\
 & IFS & 1.60 & +0.27 & +0.29 & 5.08 & 0.84 & 0.92 \\
 & AIFS & 1.38 & \textbf{+0.04} & \textbf{+0.05} & \textbf{4.54} & \textbf{0.88} & \textbf{0.94} \\
 & GFS & 1.42 & +0.08 & +0.09 & 5.48 & 0.84 & 0.81 \\
 & UM & 1.21 & -0.12 & -0.15 & 5.30 & 0.78 & 0.81 \\
\bottomhline
\end{tabular}
\end{table*}

\subsection{Orographic precipitation over the Western Ghats and northeast India}

\begin{figure*}[!t]
\includegraphics[width=0.8\textwidth]{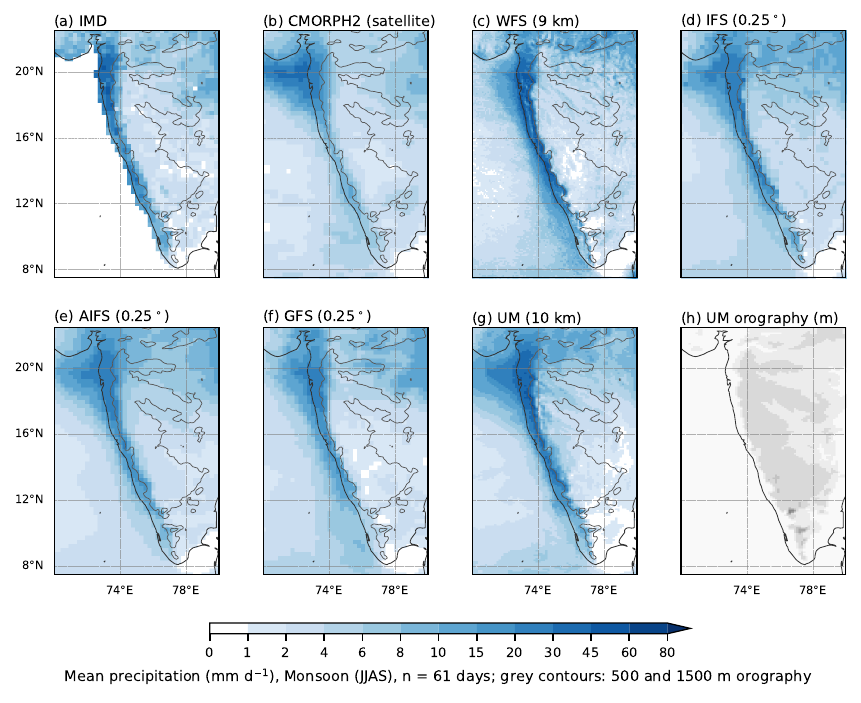}
\caption{Mean precipitation (mm\,d$^{-1}$) over the Western Ghats during the monsoon months
from (a) IMD, (b) CMORPH2 and (c--g) the day-1 forecasts on their output grids, with (h) UM
orography (grey shading: 0, 200, 500, 1000, 1500, 2000 and 3000\,m). Grey contours in (a)--(g)
mark the 500 and 1500\,m orography.}
\label{fig:wg}
\end{figure*}

The IMD analysis shows the monsoon maximum over the Western Ghats as a narrow band along the
windward slopes, with mean values locally exceeding 30\,mm\,d$^{-1}$, and a sharp decrease towards the rain
shadow of the Deccan plateau (Fig.~\ref{fig:wg}). This structure is reproduced most closely by
WFS and the UM, whose fine output grids (about 9 and 10\,km) resolve the width of the band; the systems
available only on 0.25$^\circ$ grids produce a broader, weaker maximum that extends offshore, and the CMORPH2 satellite
estimate places its maximum offshore of the northern Konkan coast. Averaged over the Western
Ghats region, IMD gives 7.19\,mm\,d$^{-1}$ (CPC: 7.00); WFS (8.50, +18\,\%) and the UM (9.68, +35\,\%)
are too wet, IFS (8.04) and AIFS (7.88) somewhat less so, and GFS (5.70, $-21$\,\%) is too dry
(Table~\ref{tab:regions}). In the pre-monsoon season, however, WFS produces twice the IMD rainfall
over the Western Ghats (2.05 against 1.05\,mm\,d$^{-1}$), whereas the global models are within
$-23$ to +10\,\% of it.

\begin{figure*}[!t]
\includegraphics[width=\textwidth]{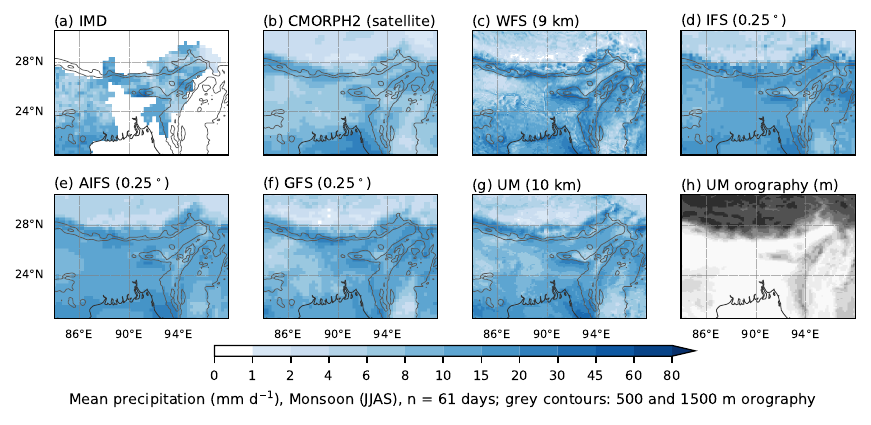}
\caption{As Fig.~\ref{fig:wg} but for northeast India and the eastern Himalayan foothills.
IMD data are available over Indian territory only.}
\label{fig:ne}
\end{figure*}

Over northeast India and the Himalayan foothills (Fig.~\ref{fig:ne}) all systems overestimate
monsoon rainfall: IMD gives 9.63\,mm\,d$^{-1}$ (CPC: 9.15), WFS and the IFS about 13.1\,mm\,d$^{-1}$ (+37\,\%),
GFS 12.1, AIFS 11.9 and the UM 11.5\,mm\,d$^{-1}$. WFS resolves the foothill band and the enhancement
over the Shillong Plateau in the most detail, but with the largest excess. Over central India,
the core monsoon zone, the GFS mean (8.79\,mm\,d$^{-1}$) matches IMD (8.72) and CPC (8.93), the UM is
8\,\% too wet and WFS, IFS and AIFS are 15--18\,\% too wet. In the pre-monsoon season WFS
(0.61\,mm\,d$^{-1}$) and the UM (0.55) match the small IMD mean over central India (0.60), while
the IFS, GFS and AIFS give only half of it.

\begin{table*}[!t]
\caption{Seasonal mean day-1 precipitation (mm\,d$^{-1}$) averaged over the land regions of Fig.~\ref{fig:domain} (IMD-covered cells only) for the pre-monsoon (MAM) and monsoon (July and September) seasons. IMD: IMD--NCMRWF merged gauge--satellite analysis (reference); CPC: CPC Unified gauge analysis (0.5$^\circ$); CMORPH2: satellite estimate on the IMD grid.}
\label{tab:regions}
\small
\begin{tabular}{llrrrrrrrr}
\tophline
Season & Region & IMD & CPC & CMORPH2 & WFS & IFS & AIFS & GFS & UM \\
\middlehline
Pre-monsoon (MAM) & Domain & 1.58 & -- & 2.55 & 2.01 & 1.70 & 1.63 & 1.50 & 1.87 \\
 & India (land) & 1.46 & 1.62 & 2.51 & 1.90 & 1.57 & 1.48 & 1.37 & 1.75 \\
 & Western Ghats & 1.05 & 1.27 & 2.26 & 2.05 & 0.98 & 0.83 & 1.15 & 0.81 \\
 & Central India & 0.60 & 0.75 & 1.67 & 0.61 & 0.38 & 0.30 & 0.36 & 0.55 \\
 & NE India & 6.66 & 6.31 & 7.73 & 8.43 & 8.00 & 8.31 & 6.42 & 9.33 \\
\middlehline
Monsoon (JJAS) & Domain & 7.16 & -- & 6.11 & 8.09 & 8.29 & 8.08 & 6.87 & 7.83 \\
 & India (land) & 7.31 & 7.41 & 6.25 & 8.26 & 8.53 & 8.32 & 7.00 & 8.01 \\
 & Western Ghats & 7.19 & 7.00 & 5.46 & 8.50 & 8.04 & 7.88 & 5.70 & 9.68 \\
 & Central India & 8.72 & 8.93 & 7.22 & 10.04 & 10.26 & 10.16 & 8.79 & 9.38 \\
 & NE India & 9.63 & 9.15 & 8.29 & 13.18 & 13.13 & 11.85 & 12.13 & 11.48 \\
\bottomhline
\end{tabular}
\end{table*}

\subsection{Day-to-day variability}

\begin{figure*}[!t]
\includegraphics[width=\textwidth]{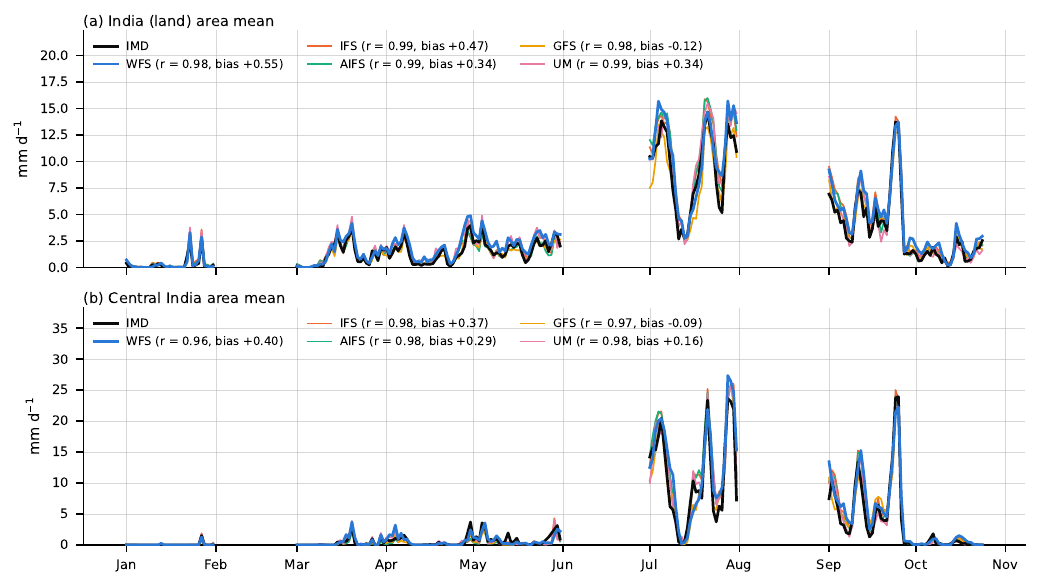}
\caption{Daily area-mean day-1 precipitation (mm\,d$^{-1}$) over (a) India (land) and
(b) central India, with the correlation $r$ and mean bias (mm\,d$^{-1}$) of each model with respect
to IMD. Gaps correspond to periods without WFS forecasts.}
\label{fig:ts}
\end{figure*}

All systems reproduce the day-to-day variability of rainfall averaged over India almost
perfectly at day 1 (Fig.~\ref{fig:ts}): the correlation with IMD is 0.98 for WFS and GFS and
0.99 for the IFS, AIFS and the UM, and 0.96--0.98 over central India. These correlations are
higher than those obtained against CMORPH2 (0.92--0.93), and higher than the correlation between
CMORPH2 and IMD themselves (0.94; Table~\ref{tab:window}): at the scale of India, the day-1
forecasts agree better with the gauge analysis than the satellite estimate does. The systems
differ in the amplitude of the rain events, with WFS, IFS, AIFS and the UM overestimating most
monsoon peaks and GFS slightly underestimating them.

\subsection{Categorical and neighbourhood skill}

\begin{figure*}[!t]
\includegraphics[width=\textwidth]{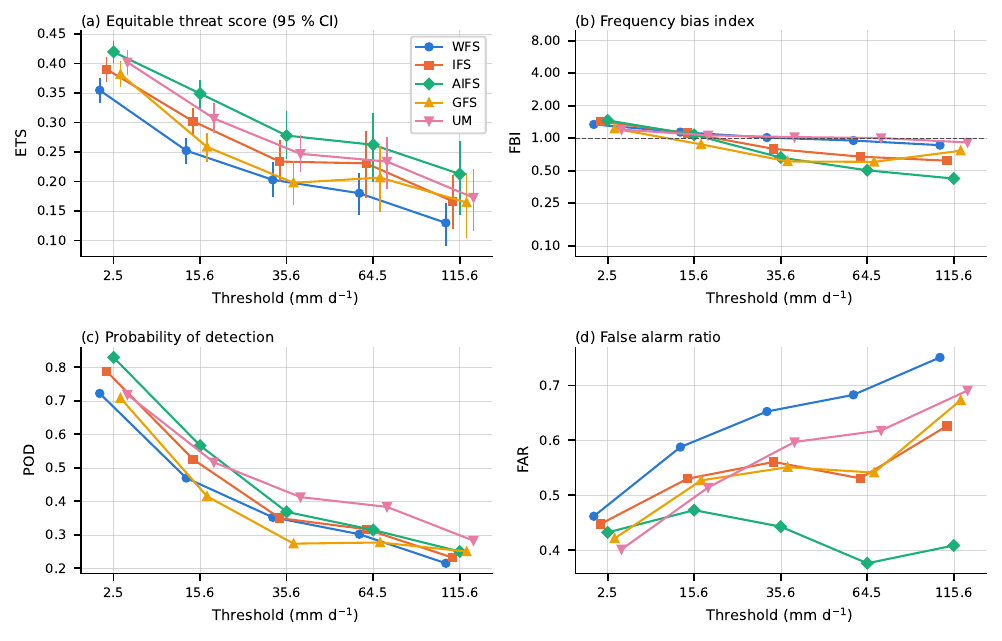}
\caption{(a) Equitable threat score with 95\,\% bootstrap confidence intervals,
(b) frequency bias index, (c) probability of detection and (d) false-alarm ratio of day-1
daily precipitation over India (land) with respect to IMD for the IMD rainfall thresholds,
all days. Symbols are offset horizontally for clarity.}
\label{fig:cat}
\end{figure*}

Against the gauge analysis (Fig.~\ref{fig:cat}), AIFS again has the highest ETS at every
threshold (0.42 at 2.5\,mm\,d$^{-1}$, 0.35 at 15.6, 0.26 at 64.5 and 0.21 at 115.6\,mm\,d$^{-1}$), followed
by the UM and the IFS, while WFS has the lowest ETS at all thresholds except 35.6\,mm\,d$^{-1}$, where
GFS is marginally lower (0.25 at 15.6\,mm\,d$^{-1}$ and 0.18 at 64.5\,mm\,d$^{-1}$). For heavy rain the
differences are smaller than against satellite estimates: at 64.5\,mm\,d$^{-1}$ the 95\,\% confidence
interval of the WFS ETS (0.14--0.22) overlaps those of all other systems.

The frequency bias reveals a picture quite different from the satellite-based verification.
All systems forecast light rain too often (FBI 1.20--1.46 at 2.5\,mm\,d$^{-1}$). For heavy rain, WFS
(FBI 0.95 at 64.5 and 0.86 at 115.6\,mm\,d$^{-1}$) and the UM (1.00 and 0.91) are almost unbiased,
whereas the global models underpredict the number of heavy-rain events: the IFS (0.67), GFS
(0.60) and especially AIFS (0.50 at 64.5 and 0.42 at 115.6\,mm\,d$^{-1}$). The lower ETS of WFS
therefore reflects the placement rather than the number of heavy-rain events: its false-alarm
ratio at 64.5\,mm\,d$^{-1}$ (0.68) is higher than that of AIFS (0.38), while its probability of detection
(0.30) is similar to those of the IFS, AIFS and GFS (0.28--0.32) and lower than that of the UM (0.38). In the monsoon months, the ETS at
64.5\,mm\,d$^{-1}$ is 0.28 for AIFS, 0.27 for the UM, 0.25 for the IFS, 0.22 for GFS and 0.20 for WFS.

\begin{figure*}[!t]
\includegraphics[width=\textwidth]{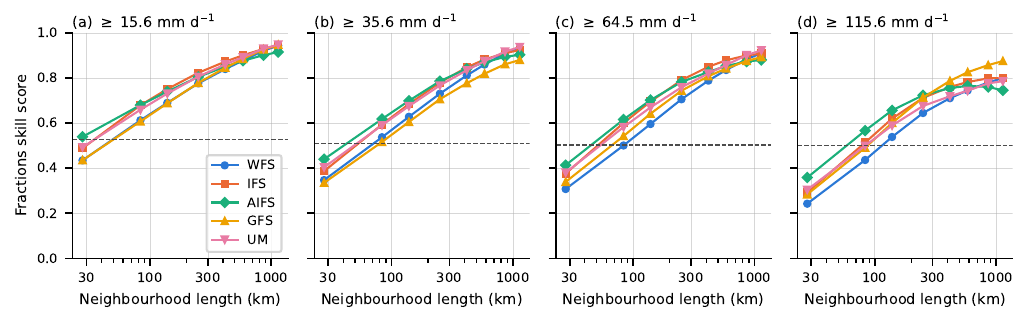}
\caption{Fractions skill score with respect to IMD as a function of neighbourhood length over
the Indian land area for thresholds of (a) 15.6, (b) 35.6, (c) 64.5 and (d) 115.6\,mm\,d$^{-1}$.
The dashed line marks the useful-skill level $0.5+f_\mathrm{o}/2$.}
\label{fig:fss}
\end{figure*}

The fractions skill score over the Indian land area (Fig.~\ref{fig:fss}) shows that all systems
reach useful skill for moderate rain (15.6 and 35.6\,mm\,d$^{-1}$) at a neighbourhood of about 80\,km,
AIFS already at the grid scale for 15.6\,mm\,d$^{-1}$. For rain above 64.5\,mm\,d$^{-1}$ the IFS, AIFS, GFS
and the UM become useful at about 80\,km and WFS at about 140\,km; for rain above
115.6\,mm\,d$^{-1}$ the IFS and AIFS become useful at about 80\,km and WFS, GFS and the UM at about
140\,km. At the grid scale WFS has the lowest FSS for every threshold (0.31 at 64.5\,mm\,d$^{-1}$ against
0.34--0.41), but the differences shrink with increasing neighbourhood, and at 1140\,km the UM
(0.92) and WFS (0.91) have the highest FSS for 64.5\,mm\,d$^{-1}$, and AIFS the lowest (0.88).
For the most intense rain (115.6\,mm\,d$^{-1}$) AIFS has the highest FSS up to about 250\,km but the
lowest beyond about 850\,km (0.75 at 1140\,km, against 0.79--0.87), because it underestimates the
area of heavy rain. Over land, the advantage of WFS and the UM at large scales that the
satellite-based, land-and-ocean verification suggests is much reduced.

\subsection{Distribution of daily rain rates}

\begin{figure*}[!t]
\includegraphics[width=\textwidth]{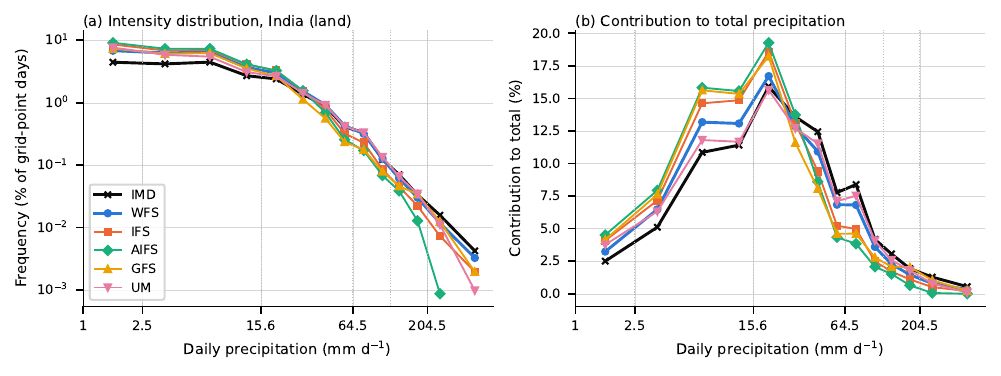}
\caption{(a) Frequency (\% of grid-point days, logarithmic scale) and (b) fractional
contribution to the total precipitation of daily precipitation classes over India (land) on
the IMD grid, all days. Dotted lines mark the IMD thresholds.}
\label{fig:pdf}
\end{figure*}

The intensity distributions (Fig.~\ref{fig:pdf}) confirm these results. Rain of at least
1\,mm\,d$^{-1}$ falls on 21.5\,\% of the grid-point days in the IMD analysis, but on 28--34\,\% in the
forecasts, so all systems produce too many days with light rain. In the heavy tail, WFS and the UM
reproduce the gauge-based distribution closely: rain above 64.5\,mm\,d$^{-1}$ occurs on 0.55 and 0.58\,\%
of the grid-point days (IMD: 0.58\,\%), and their 99th percentiles (49.5 and 50.0\,mm\,d$^{-1}$) match that of
IMD (49.8\,mm\,d$^{-1}$). For WFS this is consistent with its double-moment rain microphysics,
which lets the raindrop size distribution evolve independently of the rain mass
\citep{Morrison2009}, although the comparable result of the single-moment UM shows that
resolution also contributes. The IFS, GFS and AIFS underestimate the heavy tail: the frequency of rain above
64.5\,mm\,d$^{-1}$ is 0.39\,\% for the IFS, 0.35\,\% for GFS and 0.29\,\% for AIFS, and above 204.5\,mm\,d$^{-1}$
AIFS produces almost no events (0.001\,\% against 0.020\,\% in IMD and 0.015\,\% in WFS). Consequently the
global models draw too much of their rainfall from the 5--25\,mm\,d$^{-1}$ classes and too little from
events above 35\,mm\,d$^{-1}$, whereas WFS and the UM have the most realistic partitioning
(Fig.~\ref{fig:pdf}b). This is the opposite of the conclusion reached against CMORPH2, which records
heavy rain over land less than half as often as the gauge analysis (0.26 against 0.58\,\% of
grid-point days above 64.5\,mm\,d$^{-1}$).

\subsection{Diurnal cycle and model spin-up}

\begin{figure*}[!t]
\includegraphics[width=\textwidth]{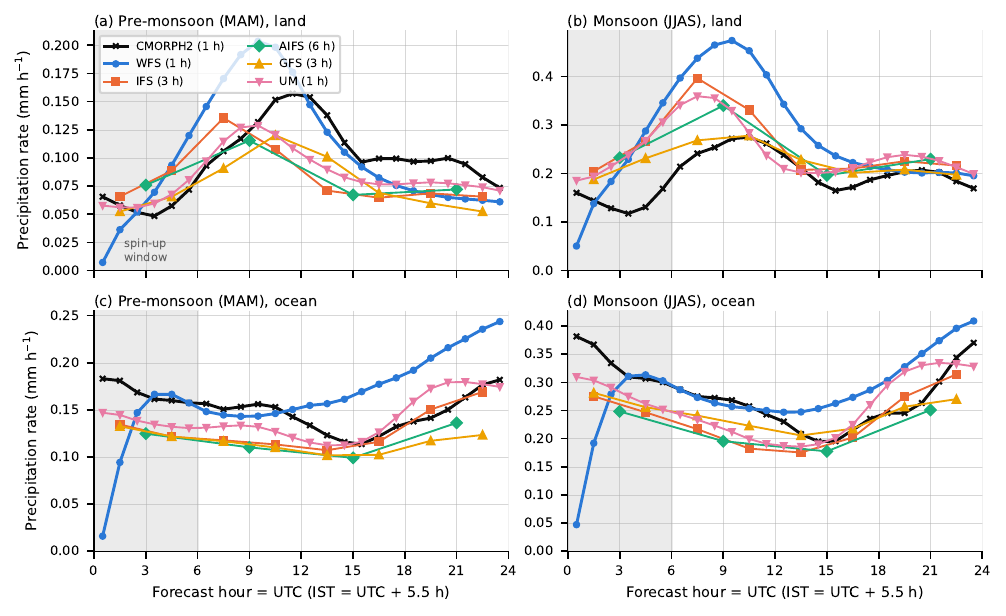}
\caption{Mean precipitation rate (mm\,h$^{-1}$) as a function of forecast hour (= UTC) over
(a, b) land and (c, d) ocean in the WFS evaluation domain (61--101$^\circ$\,E, 2--39$^\circ$\,N)
during (a, c) the pre-monsoon season and (b, d) the monsoon months, verified against CMORPH2
because the IMD analysis is daily. The grey band marks the first 6 forecast hours.}
\label{fig:diurnal}
\end{figure*}

\begin{figure*}[!t]
\includegraphics[width=\textwidth]{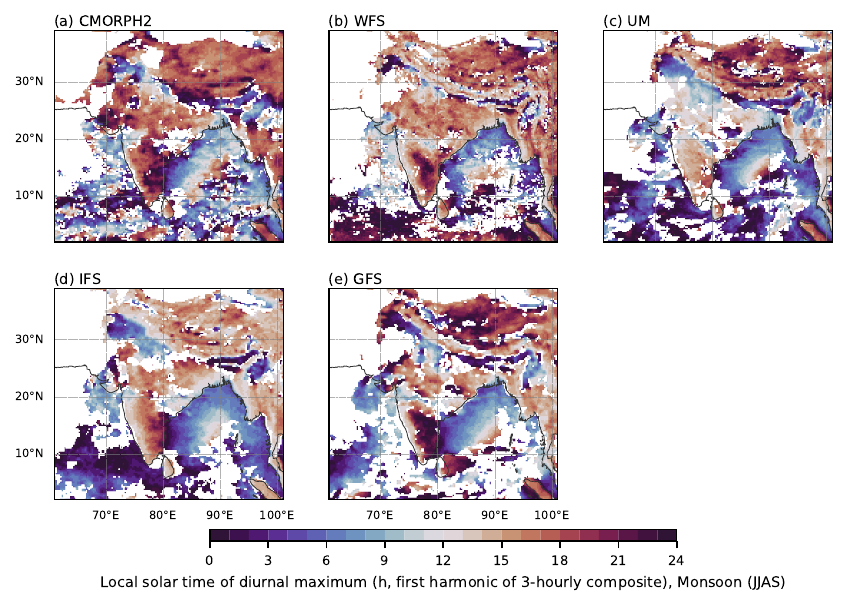}
\caption{Local solar time (h) of the diurnal precipitation maximum during the monsoon months,
from the first harmonic of the 3-hourly composite, for (a) CMORPH2, (b) WFS, (c) UM, (d) IFS and
(e) GFS. Grid cells with a mean below 1\,mm\,d$^{-1}$ or a normalised amplitude below 0.2 are blank.}
\label{fig:phase}
\end{figure*}

Because the IMD analysis is daily, the diurnal cycle is evaluated against CMORPH2
(Figs.~\ref{fig:diurnal} and \ref{fig:phase}). WFS produces almost no precipitation in the first
forecast hour and needs about 3\,h over land and 4\,h over the oceans to reach the observed rate,
whereas the IFS, GFS and UM, which start from analyses cycled with their own forecast models, show
no such deficit. Since GFS starts from essentially the same analysis as WFS (Sect.~\ref{sec:wfs}),
the spin-up is not a property of the analysis itself; it is consistent with the time the WFS physics
needs to build up clouds and convection from an initial state that was not produced by WFS forecasts.
Over land, WFS convection then develops too early and too strongly: between 03:00 and 08:00\,UTC
(08:30--13:30 IST) its precipitation rate is 1.4--2.2 times the observed one, and in the monsoon
months its peak rate is 0.47 against 0.28\,mm\,h$^{-1}$. The timing of the maximum is nevertheless the
most realistic of the physics-based models over central India (15.7\,h local solar time, against
16.9\,h in CMORPH2, 15.0\,h in GFS, 14.8\,h in the IFS and 12.5\,h in the UM). The spin-up
partly offsets the excess of daytime rain in the daily totals.

\subsection{A heavy-rainfall case: 25 September 2026}

\begin{figure*}[!t]
\includegraphics[width=\textwidth]{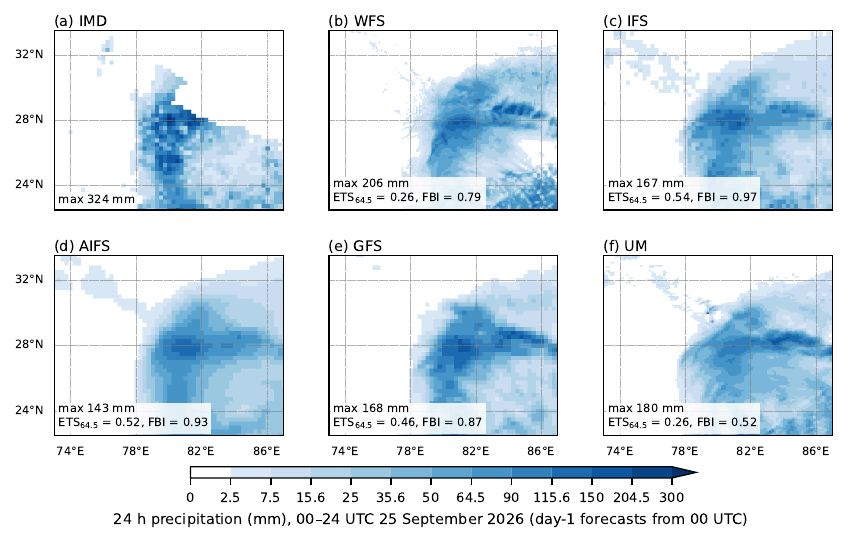}
\caption{24\,h precipitation (mm) on 25 September 2026 from (a) IMD (03:00\,UTC 25 September to
03:00\,UTC 26 September) and (b--f) the day-1 forecasts initialised at 00:00\,UTC on 25 September
(00:00--24:00\,UTC) on their output grids. The maximum within the window and, for the forecasts, the
ETS and frequency bias for 64.5\,mm\,d$^{-1}$ computed on the 0.25$^\circ$ grid are given in each panel.}
\label{fig:case}
\end{figure*}

The day with the largest area of IMD rainfall above 115.6\,mm\,d$^{-1}$ in the verification period was
25 September 2026 (90 grid cells), when a belt of heavy rain extended along 27--29$^\circ$\,N over
western Uttar Pradesh and the adjoining Terai, with a maximum of 324\,mm in a 0.25$^\circ$ cell near
28$^\circ$\,N, 80$^\circ$\,E (Fig.~\ref{fig:case}). According to IMD \citep{IMDPR20260925}, a
fresh western disturbance, a mid-tropospheric trough along about 72$^\circ$\,E north of 28$^\circ$\,N,
was approaching north India, while a depression that had weakened from a deep depression lay over
south Chhattisgarh and adjoining south interior Odisha and moved north-northwestwards; IMD
attributed the heavy to extremely heavy rainfall forecast for Uttar Pradesh and Uttarakhand on
25--27 September to these two systems. All five systems predicted a rain belt in the right latitude band at day 1. The IFS
(ETS 0.54 and FBI 0.97 for 64.5\,mm\,d$^{-1}$ within the window), AIFS (0.52) and GFS (0.46) placed it
best over the plains. WFS and the UM (ETS 0.26 for both) concentrated the heaviest rain further
north-east along the Himalayan foothills, partly outside the area covered by the IMD analysis,
and underestimated the rain over the plains (FBI 0.79 and 0.52). None of the systems reproduced
the observed peak accumulation; the highest forecast values within the window were 206\,mm in
WFS and 180\,mm in the UM on their output grids.

\subsection{Sensitivity to the reference and to the accumulation window}\label{sec:sensitivity}

Table~\ref{tab:window} quantifies the two main sources of uncertainty in this evaluation. When
CMORPH2 is accumulated over the IMD window (03--03\,UTC) instead of the forecast window
(00--24\,UTC), its scores against IMD change by about 7\,\% at most (ETS at 64.5\,mm\,d$^{-1}$: 0.22 against
0.21; RMSE: 7.46 against 7.52\,mm\,d$^{-1}$). The 3\,h offset between the forecast and gauge windows is
therefore small compared with the differences between the systems. The satellite estimate
itself, however, is not a better proxy for the gauge analysis than the day-1 forecasts: its ETS
is comparable to that of the best forecast at 15.6\,mm\,d$^{-1}$ (0.35, AIFS: 0.35) and lies within the
range of the forecasts at 64.5\,mm\,d$^{-1}$ (0.21), and its correlation with the IMD area-mean series (0.94) is lower than theirs (0.98--0.99).

Comparing the present results with a verification of the same forecasts against CMORPH2 over
land and ocean shows which conclusions depend on the reference. Robust to the reference are
the high correlation of all systems at the scale of India, the higher grid-point RMSE and lower
ETS of WFS, the best point-wise scores of AIFS, the realistic small-scale variability of WFS,
and the wet bias of all systems over northeast India. Dependent on the reference are the
frequency of heavy rain, which WFS and the UM appear to overpredict by a factor of two to five
against satellite estimates but reproduce against gauges; the pre-monsoon bias over land, which
is negative for all global models against CMORPH2 but small against IMD and CPC; and the
neighbourhood skill for heavy rain, where the advantage of WFS and the UM arises mainly from
oceanic convection that the gauge analysis does not cover.

\begin{table}[!htb]
\caption{Sensitivity to the accumulation window and to the reference. Scores against IMD over India (land) for CMORPH2 accumulated over the forecast window (00--24\,UTC) and over the IMD window (03--03\,UTC), and for the five day-1 forecasts (00--24\,UTC), on the 204 dates for which both CMORPH2 windows are available.}
\label{tab:window}
\footnotesize
\setlength{\tabcolsep}{3.5pt}
\begin{tabular}{lrrrrr}
\tophline
 & Bias & RMSE & $r$ & ETS$_{15.6}$ & ETS$_{64.5}$ \\
\middlehline
CMORPH2 00--24\,UTC & +0.20 & 7.52 & 0.94 & 0.35 & 0.21 \\
CMORPH2 03--03\,UTC & +0.20 & 7.46 & 0.94 & 0.36 & 0.22 \\
\middlehline
WFS & +0.54 & 9.94 & 0.98 & 0.25 & 0.18 \\
IFS & +0.47 & 8.79 & 0.99 & 0.30 & 0.23 \\
AIFS & +0.34 & 7.60 & 0.99 & 0.35 & 0.26 \\
GFS & -0.12 & 9.09 & 0.98 & 0.26 & 0.21 \\
UM & +0.33 & 9.04 & 0.99 & 0.30 & 0.23 \\
\bottomhline
\end{tabular}
\end{table}

%% ---------------------------------------------------------------------------
\conclusions\label{sec:conclusions}

We have verified 208 day-1 precipitation forecasts of WFS, a customised NWP system, in its
regional configuration at 9\,km over South Asia with customised physics, and of four
leading global systems -- the ECMWF IFS and AIFS, NCEP GFS and the Met Office UM -- against the
IMD--NCMRWF merged gauge--satellite rainfall analysis over India between January and October 2026.
The main conclusions are as follows.

\begin{enumerate}
\item WFS reproduces the observed intensity of Indian rainfall. Its frequency of heavy rain
($\ge$64.5\,mm\,d$^{-1}$; frequency bias 0.95) and its 99th percentile of daily rainfall
(49.5 against 49.8\,mm\,d$^{-1}$) agree closely with the gauge analysis, as do those of the 10\,km
UM, whereas the IFS, GFS and especially AIFS underpredict the frequency of heavy rain by
33--50\,\% and that of extreme rain even more.
\item WFS provides the most realistic fine-scale structure. It retains 84--91\,\% of the observed
spatial variance at 90--260\,km (IFS: 36--58\,\%, AIFS: 1--16\,\%), resolves the narrow Western
Ghats coastal maximum and the rainfall of the Himalayan foothills and the Shillong Plateau, and,
of the physics-based systems, places the afternoon rainfall maximum over central India closest to
the observed time.
\item All systems reproduce the day-to-day variability of rainfall over India very well at day 1
(correlation 0.98--0.99), better than a satellite estimate does.
\item The main area for improvement is the placement of heavy rain at the grid scale: WFS has the
lowest ETS and the highest false-alarm ratio, and needs a neighbourhood of about 140\,km, against
about 80\,km for the best global systems, to reach useful skill above 64.5\,mm\,d$^{-1}$. At
scales of about 1000\,km its FSS for heavy rain (0.91) is among the highest.
\item All systems except GFS are too wet over India (+11 to +18\,\%). The WFS excess (+18\,\%) occurs
mainly outside the monsoon season (+27\,\% pre-monsoon, +35\,\% post-monsoon); in the monsoon months
WFS (+13\,\%) is less wet than the IFS (+16\,\%). All systems overestimate monsoon rainfall over
northeast India.
\item AIFS has the best point-wise skill at all thresholds, but its fields are very smooth and it
produces about half the observed number of heavy-rain events.
\item Gauge observations are essential for judging heavy-rain intensity: a satellite-based
verification would wrongly suggest that WFS and the UM overpredict heavy rain, and that the global
models are too dry before the monsoon. The 3\,h offset between the forecast and gauge accumulation
windows has a small effect (about 7\,\% at most) on the scores.
\end{enumerate}

These results show that WFS already captures the intensity and fine-scale structure of Indian
rainfall that matter most for heavy-rainfall warnings, and that its remaining errors lie mainly
in the placement of convective rain and the rainfall excess outside the monsoon season. Because
WFS starts from essentially the same analysis as GFS and is driven by GFS at its lateral boundaries,
the contrast between them reflects the resolution and physics of WFS: with its 9\,km grid and
customised physics, WFS raises the frequency bias of heavy
rain ($\ge$64.5\,mm\,d$^{-1}$) from 0.60 to 0.95 and the 99th percentile from 37.9 to
49.5\,mm\,d$^{-1}$ (IMD: 49.8), at the cost of a lower ETS (0.18 against 0.21) and more false alarms
at this threshold. The
precipitation spin-up and the early and strong daytime convection over land identified from the
hourly output are the most direct targets for the next version.

WeatherEx is developing the next version of WFS through a further customisation for the Indian
region, building on the experience gained in this study. The results above set its priorities:
reducing the false alarms of heavy rain by further refining the customised Kain--Fritsch convection
in the convective grey zone \citep{Weisman1997,Prein2015}, delaying the early and strong daytime
convection over land, and reducing the rainfall excess outside the monsoon season, while retaining
the realistic intensity and fine-scale structure of the present version. The physics and dynamics
settings will be refined step by step and tested against gauge-based verification of the kind
presented here, with the aim of identifying the configuration best suited to Indian rainfall in all
seasons. Running WFS beyond 24\,h would, in addition, remove the spin-up from day-1 products and
allow verification over exactly the IMD window, and cycled data assimilation would address the
spin-up at its source. The evaluation covers day 1 and seven months
of a single year, without June and August; the final IMD gridded rainfall for 2026 \citep{Pai2014},
a longer sample and longer lead times will be needed to confirm these conclusions.

%% ---------------------------------------------------------------------------
%% Back matter (Elsevier declarations)
%% ---------------------------------------------------------------------------
\appendix
\setcounter{figure}{0}
\setcounter{table}{0}
\section{Seasonal bias in winter and post-monsoon}\label{app:bias}

\begin{figure*}[!t]
\includegraphics[width=\textwidth]{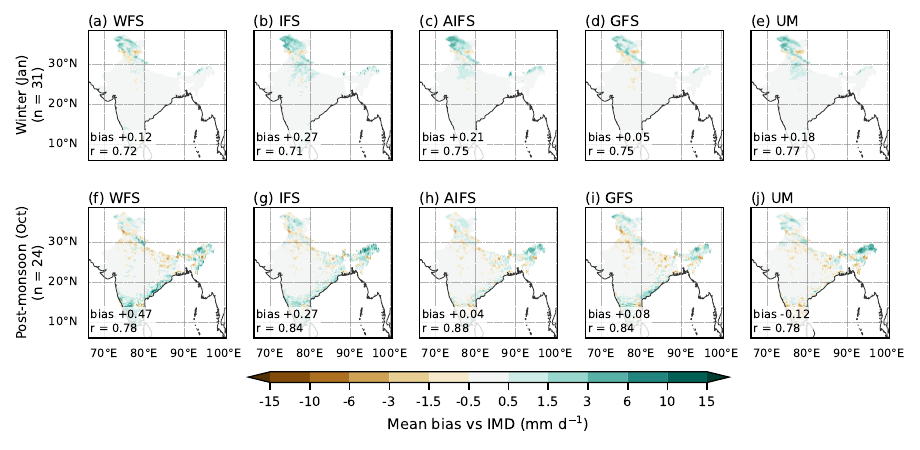}
\caption{As Fig.~\ref{fig:bias} but for winter (January) and post-monsoon (1--24 October), with
respect to IMD.}
\label{fig:biasA1}
\end{figure*}

\section*{CRediT authorship contribution statement}
\textbf{Akshay Sunil:} Methodology, Software, Writing -- review \& editing.
\textbf{Rashad P E:} Investigation, Data curation, Writing -- review \& editing.
\textbf{Hari Krishnan Suresh Varma:} Formal analysis, Software, Visualization, Writing -- original draft.
\textbf{Sooraj P:} Methodology, Software, Writing -- review \& editing.

\section*{Declaration of competing interest}
The authors declare the following financial interests/personal relationships which may be
considered as potential competing interests: all authors are affiliated with Experiqs Private
Limited, whose WeatherEx division develops and operates WFS, and which funded this study.

\section*{Funding}
This work was funded by Experiqs Private Limited.

\section*{Code and data availability}
The WFS v1 model code and its configuration are the intellectual property of Experiqs Private
Limited and cannot be made publicly available; they are available to the editor and reviewers on
request. The analysis code (download, remapping, verification and plotting scripts) is available at
\url{https://doi.org/10.5281/zenodo.24784885} \citep{SunilCode2026}. The WFS precipitation forecasts
used in this study are available at \url{https://doi.org/10.5281/zenodo.24785167}
\citep{SunilData2026}. The IMD--NCMRWF real-time merged gauge--satellite rainfall analysis was
obtained from the IMD data portal at
\url{https://imdpune.gov.in/cmpg/Realtimedata/Rainfall/Rain_Download.html}. ECMWF IFS and AIFS open
data were obtained from the ECMWF open-data archive mirrored at
\url{https://storage.googleapis.com/ecmwf-open-data/} (CC-BY-4.0); GFS forecasts from the NOAA Open
Data Dissemination archive at \url{https://noaa-gfs-bdp-pds.s3.amazonaws.com/}; Met Office global
forecasts from \url{https://met-office-atmospheric-model-data.s3.eu-west-2.amazonaws.com/} (Met Office
open data); CMORPH2 near-real-time estimates from
\url{https://ftp.cpc.ncep.noaa.gov/precip/CMORPH2/CMORPH2NRT/}; and the CPC Global Unified
Gauge-Based Analysis from NOAA PSL at \url{https://psl.noaa.gov/data/gridded/data.cpc.globalprecip.html}
(all last accessed: 17 November 2026).

\section*{Acknowledgements}
We thank IMD and NCMRWF for the real-time merged gauge--satellite rainfall analysis, and ECMWF,
NOAA/NCEP, NOAA/CPC, NOAA PSL and the Met Office for making their forecasts and analyses openly
available.

\section*{Declaration of generative AI and AI-assisted technologies in the manuscript preparation process}
During the preparation of this work the authors used Claude (Anthropic) to assist with writing the
data-processing and verification code and with drafting and editing the manuscript text. After using
this tool, the authors reviewed and edited the content as needed and take full responsibility for the
content of the published article.

\bibliographystyle{elsarticle-harv}
\bibliography{references}

\end{document}